\documentclass[sigconf, screen, dvipsnames, nonacm]{acmart}

\usepackage[T1]{fontenc}
\usepackage{booktabs}
\usepackage{graphicx}
\usepackage{microtype}
\usepackage{amsmath}
\usepackage{pgfplots}
\usepackage{url}
\usepackage{flafter}
\pgfplotsset{compat=1.18}
\usepgfplotslibrary{groupplots}

\begin{document}

\title{Stochastic Generalised Second-Price Auctions}

\author{Olivier Jeunen}
\affiliation{
  \institution{Booking.com}
\city{Amsterdam}
  \country{The Netherlands}
}
\email{olivier.jeunen@booking.com}
\author{Eric Koepke}
\affiliation{
  \institution{Booking.com}
    \city{Amsterdam}
  \country{The Netherlands}
}
\email{eric.koepke1@booking.com}
\author{Benjamin Wang}
\affiliation{
  \institution{Booking.com}
  \city{Amsterdam}
  \country{The Netherlands}
}
\email{benjamin.wang@booking.com}

\begin{abstract}
Sponsored advertisements in marketplaces are typically allocated deterministically through a Generalised Second-Price auction, ranking ads by the expected welfare they will entail.
This creates a feedback loop in logged data: exposure is confounded with the allocated slot, near-miss candidates remain unobserved, and counterfactuals for new ranking models lack support in auction logs.
Randomisation can make these effects identifiable, but in a priced allocation it is paid for in welfare and potential revenue.
Our work studies score perturbations that concentrate exploration on near-ties, minimising opportunity cost.
We show that multiplying each score by Fr\'echet noise leaves the ranking distribution invariant to the monetary scale of an auction, induces a Plackett--Luce policy with tractable item--position propensities, and admits a per-realisation critical price that leaves the incentives of value-maximising advertisers unchanged. 
Replaying 100M production auctions under four exploration strategies, we estimate that perturbation costs a few thousandths of a percent of revenue at reallocation rates for which $\epsilon$-greedy already forgoes more than a percent, whilst scale-invariant randomisation keeps reserve-price incidence close to the deterministic baseline.
\end{abstract}

\maketitle

\section{Introduction \& Motivation}

Online marketplaces allocate sponsored ads by auction, ranking candidates on predicted advertiser value.
The workhorse mechanism is a generalised second-price (GSP) auction that ranks ads by expected welfare $s_i=b_ip_i$, where $b_i$ is the advertiser's bid and $p_i$ the predicted probability of the action they pay for (e.g. a click or conversion)~\cite{edelman2007gsp,varian2007position}.
It is simple, efficient, and deterministic: given the candidate set, the production model for $p_i$ decides the outcome.
However, determinism confounds logged data: selection and position bias are not identifiable, and counterfactual questions regarding new models cannot be answered from logged data.
The typical solution to this is to leverage propensity-weighted estimators, but they require known exposure probabilities with support over the actions a target policy would take~\cite{joachims2017unbiased}.

Recently, Yeom et al.~\cite{yeom2026breaking} proposed a method to recover approximate propensities from a bid-landscape model of the market price, leveraging exogenous sources of stochasticity.
Alternatively, one can randomise the mechanism itself, as is typical in data collection for ranking~\cite{radlinski2006randomization,vandenAkker2024practical}.
In advertising auctions, where bidder incentives dictate long-term marketplace stability, this remains non-trivial.

We propose an approach that opens up this avenue, perturbing scores such that the probability of a reallocation reflects how close the auction was. 
Jeunen et al.~\cite{jeunen2023probabilistic} perturb single-slot auction scores with Gumbel noise to learn differentiable, incentive-compatible mechanisms; we extend this to a multiplicative Fr\'echet variant that is \emph{invariant} to the monetary scale of an auction.
We show that this perturbation strategy preserves truthfulness for value maximisers (the bidder class for which GSP is incentive compatible~\cite{wilkens2017gsp}), and estimate the cost of exploration on 100M auctions replayed from a deployed quality-weighted GSP.

\section{Stochastic Generalised Second-Price Auctions}

\paragraph{Setup and perturbations.}
For each eligible ad $i$, let $b_i$ be the advertiser's bid, i.e.\ the most they will pay per click (CPC) or per action (CPA), $p_i>0$ the predicted probability of that action, and $s_i=b_ip_i$ the auction score.
In the standard, deterministic auction, the production policy ranks by decreasing $s_i$ and fills a pre-defined number of positions $K$ (either fixed or adaptive~\cite{sagtani2024adload}).
With $c_{\min}$ as the reserve price, the winner in position $i$ pays $\max(c_{\min},\,s_{i+1}/p_i)$.

A stochastic mechanism instead ranks on a noisy score $\widetilde{s}_i$.
One common approach for exploration in rankings is to perturb ranking scores with Gumbel-distributed noise: $\widetilde{s}_i=s_i+G_i$ with $G_i\sim\mathrm{Gumbel}(0,\beta)$~\cite{huijben2022review}.
For fixed candidate identities $(a,b)$, \(G_b-G_a\) follows a logistic distribution with scale \(\beta\), giving a pairwise bid-threshold perturbation of scale \(\beta/p_a\).
Additive noise therefore affects low-value auctions more strongly in relative terms.
Setting $\beta$ proportional to a bid-independent quality level $\bar{p}$ targets a constant dollar volatility---we refer to this variant as Adaptive Gumbel.

Alternatively, one can consider multiplicative noise,
\begin{equation}
  \widetilde{s}_i=s_iZ_i,\qquad
  Z_i\sim\mathrm{Fr\acute{e}chet}(\alpha),\quad
  \Pr(Z_i\le z)=\exp(-z^{-\alpha}),
\end{equation}
under which the winner in position $i$ pays
\begin{equation}
  c_i=\max\!\left(c_{\min},\,\frac{\widetilde{s}_{i+1}}{p_iZ_i}\right).
  \label{eq:price}
\end{equation}
At serving time, this requires a single independent draw per candidate: ranking and pricing share a multiplicative factor, implying minimal engineering effort.
This strategy is invariant to scale by design: a multiplicative constant leaves the distribution over rankings intact.
For fixed candidate identities $(a,b)$, \(\log Z_b-\log Z_a\) follows a logistic distribution with scale \(1/\alpha\).
Thus, \(\alpha\) controls relative score perturbations, and \(\alpha\to\infty\) recovers the deterministic auction.
We evaluate Gumbel at fixed and adaptive intensity, and Fr\'echet at a single global $\alpha$.
The baseline and go-to approach for randomisation is $\epsilon$-greedy, which shuffles the candidate set uniformly with probability $\epsilon$ and prices newly promoted impressions at their runner-up or the global reserve price.

\begin{figure*}[!t]
  \centering
  \begin{tikzpicture}
\pgfplotsset{
  tradeoffaxis/.style={
    width=4.45cm,
    height=3.25cm,
    title style={font=\scriptsize, yshift=-4pt},
    xlabel near ticks,
    ylabel near ticks,
    xmin=0, xmax=20.6,
    xtick={0,10,20},
    grid=major,
    grid style={gray!20},
    tick label style={font=\scriptsize},
    label style={font=\scriptsize},
  }
}
\begin{groupplot}[
  group style={group size=3 by 1, horizontal sep=1.05cm},
  tradeoffaxis
]
\nextgroupplot[
  title={Revenue},
  ymin=-1.58, ymax=0.10,
  ytick={0,-0.5,-1,-1.5},
  legend style={
    at={(1.50,-0.38)},
    anchor=north,
    legend columns=4,
    font=\scriptsize,
    draw=none,
    /tikz/every even column/.append style={column sep=4pt}
  }
]
\addplot+[blue, mark=o, mark size=1.5, thick, dashed] coordinates {
  (1.7914,-0.0032)
  (3.4799,-0.0128)
  (5.0833,-0.0290)
  (6.2328,-0.0453)
  (11.4234,-0.1809)
  (15.8371,-0.4003)
  (19.1893,-0.6497)
};
\addlegendentry{Gumbel}
\addplot+[orange, mark=square*, mark size=1.3, thick, dashed] coordinates {
  (1.4810,-0.0027)
  (2.9155,-0.0103)
  (4.3072,-0.0239)
  (5.6544,-0.0434)
  (10.6570,-0.1830)
  (15.1026,-0.4289)
  (19.0724,-0.7855)
};
\addlegendentry{Adaptive Gumbel}
\addplot+[violet, mark=triangle*, mark size=1.7, thick] coordinates {
  (1.5495,-0.0033)
  (3.0465,-0.0131)
  (4.4917,-0.0296)
  (6.1152,-0.0573)
  (11.4232,-0.2364)
  (16.0611,-0.5409)
  (19.2095,-0.8565)
};
\addlegendentry{Fr\'echet}
\addplot+[green!55!black, mark=x, mark size=2, very thick] coordinates {
  (0.5682,-0.3702)
  (1.1355,-0.7390)
  (1.7031,-1.1078)
  (2.2729,-1.4804)
};
\addlegendentry{$\epsilon$-greedy}

\nextgroupplot[
  title={Clicks},
  xlabel={Positions changed (\%)},
  ymin=-0.86, ymax=0.08,
  ytick={0,-0.25,-0.5,-0.75}
]
\addplot+[blue, mark=o, mark size=1.5, thick, dashed] coordinates {
  (1.7914,-0.0022)
  (3.4799,-0.0085)
  (5.0833,-0.0195)
  (6.2328,-0.0305)
  (11.4234,-0.1192)
  (15.8371,-0.2610)
  (19.1893,-0.4216)
};
\addplot+[orange, mark=square*, mark size=1.3, thick, dashed] coordinates {
  (1.4810,-0.0143)
  (2.9155,-0.0326)
  (4.3072,-0.0553)
  (5.6544,-0.0814)
  (10.6570,-0.2347)
  (15.1026,-0.4641)
  (19.0724,-0.7654)
};
\addplot+[violet, mark=triangle*, mark size=1.7, thick] coordinates {
  (1.5495,-0.0016)
  (3.0465,-0.0057)
  (4.4917,-0.0140)
  (6.1152,-0.0258)
  (11.4232,-0.1065)
  (16.0611,-0.2437)
  (19.2095,-0.3863)
};
\addplot+[green!55!black, mark=x, mark size=2, very thick] coordinates {
  (0.5682,-0.1804)
  (1.1355,-0.3585)
  (1.7031,-0.5387)
  (2.2729,-0.7194)
};

\nextgroupplot[
  title={Cost-per-click},
  ymin=-1.08, ymax=0.15,
  ytick={0,-0.5,-1}
]
\addplot+[blue, mark=o, mark size=1.5, thick, dashed] coordinates {
  (1.7914,-0.0055)
  (3.4799,-0.0208)
  (5.0833,-0.0445)
  (6.2328,-0.0680)
  (11.4234,-0.2449)
  (15.8371,-0.5069)
  (19.1893,-0.7798)
};
\addplot+[orange, mark=square*, mark size=1.3, thick, dashed] coordinates {
  (1.4810,0.0180)
  (2.9155,0.0333)
  (4.3072,0.0457)
  (5.6544,0.0530)
  (10.6570,0.0505)
  (15.1026,-0.0147)
  (19.0724,-0.1486)
};
\addplot+[violet, mark=triangle*, mark size=1.7, thick] coordinates {
  (1.5495,-0.0016)
  (3.0465,-0.0073)
  (4.4917,-0.0151)
  (6.1152,-0.0316)
  (11.4232,-0.1295)
  (16.0611,-0.2964)
  (19.2095,-0.4704)
};
\addplot+[green!55!black, mark=x, mark size=2, very thick] coordinates {
  (0.5682,-0.2484)
  (1.1355,-0.4972)
  (1.7031,-0.7443)
  (2.2729,-0.9947)
};

\end{groupplot}
\end{tikzpicture}
  \caption{Trade-offs in Revenue, Clicks, and CPC against exploration intensity, as percentage changes from deterministic GSP.}
  \label{fig:tradeoffs}
\end{figure*}
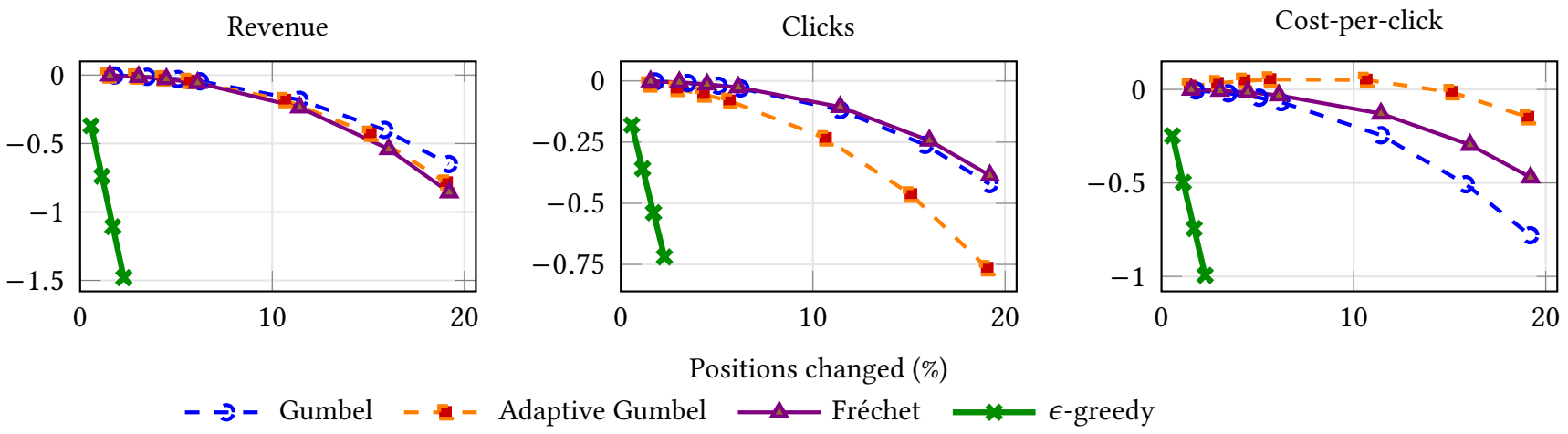

\paragraph{Propensities.}
All mechanisms have known propensities: trivial ones for $\epsilon$-greedy, which spends much of its mass on clear losers, and Plackett--Luce (PL) ones for both perturbations, with weights $e^{s_i/\beta}$ under Gumbel~\cite{huijben2022review}, which depend on the monetary scale of the auction, and scale-free weights $s_i^{\alpha}$ under Fr\'echet.
Let $T_i=\widetilde{s}_i^{-\alpha}$: since $\Pr(T_i>t)=\Pr(\widetilde{s}_i<t^{-1/\alpha})=\exp(-s_i^{\alpha}t)$, we have $T_i\sim\mathrm{Exp}(s_i^{\alpha})$.
Ranking by decreasing $\widetilde{s}_i$ thus orders ads by increasing $T_i$: an exponential race with rates $w_i=s_i^{\alpha}$.
Any prefix $(i_1,\dots,i_r)$ then has probability
\begin{equation}
  \Pr(i_1,\dots,i_r)=\prod_{t=1}^{r}
  \frac{w_{i_t}}{\sum_j w_j-\sum_{u<t}w_{i_u}}.
  \label{eq:pl}
\end{equation}
Knyazev and Oosterhuis~\cite{knyazev2026propensities} show that item--position marginals can be computed efficiently, which applies directly to both perturbation mechanisms.
These propensities open the door for off-policy evaluation of counterfactual ranking policies~\cite{bottou2013counterfactual,oosterhuis2020policy,jeunen2024normalised,jeunen2026additive}.
The odds of promoting $i$ over $j$ are $(s_i/s_j)^{\alpha}$, so exploration concentrates on near-ties and $\alpha$ trades the variance of inverse-propensity weights against a potential decrease in welfare and revenue.

\paragraph{Incentives.}
Wilkens et al.~\cite{wilkens2017gsp} argue that GSP, though not truthful for profit maximisers~\cite{edelman2007gsp}, is widely adopted because it is truthful for value maximisers: given per-action value $v_i$, they maximise expected value $v_ix_i(b)$ subject to a per-action return-on-investment constraint $c_i(b)\le v_i$.
This model closely approximates the behaviour of advertisers and their automated bidders~\cite{aggarwal2024auto}.
An auction mechanism is truthful for value maximisers when its allocation is monotone and each winner pays the smallest bid that would have retained its allocation (i.e. the critical price).
Our mechanisms retain both properties.
Rank is governed by $b_ip_iZ_i$ or $b_ip_i+G_i$, increasing in $b_i$, so the allocation is monotone.
For Fr\'echet, solving $b\,p_iZ_i=\widetilde{s}_{i+1}$ returns Eq.~\eqref{eq:price}; the additive analogue is $(\widetilde{s}_{i+1}-G_i)/p_i$ (cf.~\cite[Eq.~12]{jeunen2023probabilistic}).
That quantity can be negative, because $G_{i+1}-G_i$ is two-sided, so posted prices rely on the reserve floor to stay feasible.
Multiplicative noise keeps $\widetilde{s}_i>0$ and $c_i>0$, which is why Fr\'echet is the safer payment rule.
As such, a value maximiser's optimal bidding strategy is unchanged w.r.t. standard GSP.
This requires $\alpha$ (and $\beta$) to be independent of bids, which is easily satisfied.

\section{The Value and Cost of Exploration}
\begin{table}[t]
\centering
\caption{Lowest perturbation intensities against a matched $\epsilon$-greedy exploration rate, as percentage changes against the deterministic GSP baseline.}
\label{tab:operating}
\setlength{\tabcolsep}{5pt}
\small
\begin{tabular}{lrrrr}
\toprule
Mechanism & Ads changed & $\Delta$ revenue & $\Delta$ clicks & $\Delta$ CPC\\
\midrule
Gumbel             & 1.79\% & $-0.003$\% & $-0.002$\% & $-0.006$\%\\
Adaptive Gumbel    & 1.48\% & $-0.003$\% & $-0.014$\% & $+0.018$\%\\
Fr\'echet          & 1.55\% & $-0.003$\% & $-0.002$\% & $-0.002$\%\\
$\epsilon$-greedy  & 1.70\% & $-1.108$\% & $-0.539$\% & $-0.744$\%\\
\bottomrule
\end{tabular}
\end{table}

We consider a sample of 100M auctions and 200M allocated positions of production traffic, at seven intensities per perturbation mechanism and four for $\epsilon$-greedy.
Exploration is the share of allocated positions where randomisation changes the ad that gets shown.
We also record the average price, expected clicks, and expected revenue under the counterfactual ranking, plugging in the production model's $p_i$ for counterfactual ads.
This gives rise to a Direct Method estimate that leverages the Position-Based Model~\cite{richardson2007predicting}.
This suffices to price reallocations among candidates the production model already scores in every auction, but not to evaluate new ranking models, which is what exploration data enables.
As this model also produced the production ranking, losses are likely over-estimated.

\paragraph{Results.}
Figure~\ref{fig:tradeoffs} separates perturbation from uniform randomisation cleanly: at matched exploration rates, $\epsilon$-greedy forgoes more than a percent of revenue against a few thousandths of a percent for all perturbation strategies (Table~\ref{tab:operating}).
Uniform exploration displaces clear winners, and a shuffled runner-up bears no relation to the competitive boundary, so explored impressions fall back to reserve pricing; under perturbation, the runner-up remains a near-competitor.
At the highest intensities shown, $\epsilon$-greedy increased the floor-hit rate by 15\% (relative), whereas Fr\'echet increased it by only 3\% whilst changing eight times as many allocated ads.

Fixed-scale Gumbel noise decreases prices most, Adaptive Gumbel stabilises them at a cost in clicks, and Fr\'echet's relative perturbation balances both.
We validated that computed item--position propensities and realised allocation frequencies matched~\cite[\S 3.3]{li2015counterfactual}.
\emph{Where} perturbation explores matters as much as \emph{how much}: at its highest tested intensity, Fr\'echet changes 19\% of allocated positions, yet 65--75\% of displaced impressions per slot come from an adjacent rank, and distinct winning ads rise by only 0.2\% ($\epsilon$-greedy: 2.8\%, bought by promoting clear auction losers).
Perturbation thus automates the adjacent swaps used to collect unbiased click feedback~\cite{radlinski2006randomization} and provides the position variation needed to estimate position bias~\cite{joachims2017unbiased}---whilst supporting evaluation of updated ranking models, whose small score changes flip near-ties first.

\section{Discussion \& Conclusion}
Our perturbation strategies combine scale-invariance, tractable propensities and unchanged advertiser incentives with a negligible replay-estimated cost in revenue and clicks, opening the door for position bias estimation and off-policy evaluation~\cite{bottou2013counterfactual,oosterhuis2020policy}.

We believe our work opens up a range of interesting avenues for future work, such as extensions of our perturbation approaches to alternative auction mechanisms, and leveraging propensities for off- as well as on-line evaluation~\cite{Gilotte2018,Jeunen2026_Accelerating}.



\begin{acks}
    We would like to thank Bram van den Akker and Onno Zoeter for valuable comments and discussion on earlier drafts of this paper.
\end{acks}

\balance
\bibliographystyle{ACM-Reference-Format}
\bibliography{references}

\end{document}